\newif\ifarxiv
\arxivtrue
\ExplSyntaxOn
\str_if_eq:eeT { \jobname } { asymptotic_safety_leptogenesis_arxiv } { \arxivtrue }
\ExplSyntaxOff

\PassOptionsToClass{aps,prl,reprint}{revtex4-2}
\ifarxiv
  \PassOptionsToClass{11pt,tightenlines,floatfix}{revtex4-2}
\fi
\documentclass[superscriptaddress,longbibliography]{revtex4-2}

\newcommand{\letterfigurewidth}{\columnwidth}
\ifarxiv
  \usepackage[letterpaper,margin=26mm,bottom=30mm,includehead,headsep=12pt]{geometry}
  \renewcommand{\letterfigurewidth}{0.60\textwidth}
  \renewenvironment{figure}[1][t]{\begin{figure*}[#1]\centering}{\end{figure*}}
  \renewenvironment{table}[1][t]{\begin{table*}[#1]}{\end{table*}}
\fi
\usepackage[T1]{fontenc}
\usepackage[utf8]{inputenc}
\usepackage{amsmath,amssymb}
\usepackage{graphicx}
\graphicspath{{figures/}}
\usepackage[hidelinks,bookmarks=false]{hyperref}
\newcommand{\BL}{{B\!-\!L}}
\newcommand{\mpl}{\overline{M}_{\mathrm{Pl}}}
\newcommand{\gev}{\,\mathrm{GeV}}
\newcommand{\tev}{\,\mathrm{TeV}}
\newcommand{\mcrit}{M_H^{\mathrm{crit}}}
\newcommand{\prlhead}[1]{\par\textit{#1---}\ignorespaces}

\begin{document}
\brokenpenalty=10000 \clubpenalty=10000 \widowpenalty=10000
\title{Planck-Scale Higgs Criticality Points to a TeV-Scale $B\!-\!L$ Sector and Resonant Leptogenesis}

\author{Jan H. Kwapisz}
\affiliation{Faculty of Physics, University of Warsaw, Pasteura 5, 02-093 Warsaw, Poland}
\author{Pawe\l{} Przyby\l{}a}
\affiliation{Faculty of Physics, University of Warsaw, Pasteura 5, 02-093 Warsaw, Poland}\affiliation{National Centre for Nuclear Research, Pasteura 7, 02-093 Warsaw, Poland}
\author{Bart\l{}omiej Zglinicki}
\email[Contact author:\ifarxiv\newline\else\space\fi]{Bartlomiej.Zglinicki@fuw.edu.pl}
\affiliation{Faculty of Physics, University of Warsaw, Pasteura 5, 02-093 Warsaw, Poland}

\begin{abstract}
If the Higgs quartic nearly vanishes at the Planck scale, as asymptotic safety suggests, the Higgs mass is predicted. In the minimal $B\!-\!L$ model, the new gauge coupling lowers it by 1.5~GeV. This brings it within $2\sigma$ of the measured value only for $g_{B\!-\!L}\approx0.36$, near its upper limit, and a top Yukawa coupling $3\sigma$ below its central value. The new particles lie at the 10~TeV scale, so thermal leptogenesis has to be resonant. The $B\!-\!L$ gauge coupling keeps the heavy neutrinos near equilibrium, yet in the unflavored approximation, some spectra yield a baryon asymmetry of the observed magnitude.
\end{abstract}

\maketitle

\prlhead{Introduction}There are many hints that gravity is asymptotically safe~\cite{Weinberg1979,Reuter1998,Eichhorn2019,PastorGutierrez2023}. Near the Planck scale, its fluctuations add a term $a_jf(\mu)x_j$ to the beta function of each matter coupling $x_j$~\cite{Daum2010,Zanusso2010,Narain2010,ChristiansenEichhorn2017,FolkertsLitimPawlowski2012}. Shaposhnikov and Wetterich noted that if $a_\lambda$ is positive, the Gaussian fixed point of the Higgs quartic coupling is repulsive in the ultraviolet (UV). The quartic coupling must therefore nearly vanish at the Planck scale, making the Higgs mass a prediction~\cite{ShaposhnikovWetterich2010,Pawlowski2019,EichhornHamada2018}. In the Standard Model (SM), the predicted value lies close to the lower bound from vacuum stability up to the Planck scale~\cite{Hung1979,Cabibbo1979,Degrassi2012,Buttazzo2013,Chigusa2018} and, for the measured top-quark mass, above the measured Higgs mass~\cite{Bezrukov2012,Buttazzo2013}.

Yet the mismatch is small, so new particles coupled to the SM can bring the prediction down. Gauge interactions decrease the top Yukawa coupling toward the UV and weaken its destabilizing loop, while scalar portals stabilize the quartic~\cite{DiChiara2015,Das2017,Coriano2016,EichhornPaulyRay2021,EichhornPauly2021}. On the other hand, additional fermion Yukawa couplings raise the predicted mass~\cite{ChenTang2012,EliasMiro2012}. In Ref.~\cite{Kwapisz2019}, one of us found that a gauge boson of baryon minus lepton number ($\BL$) lighter than $2M_t$ brings the two-loop prediction down to the measured value. Since this effect accumulates between the new threshold and the Planck scale, the new particles have to be light and couple strongly, and the measured Higgs mass gives upper bounds on their masses. Similar UV conditions were applied to the top-quark mass~\cite{EichhornHeld2018Top}, Abelian couplings~\cite{EichhornVersteegen2018}, neutrino masses~\cite{DomenechGoodsellWetterich2021,KowalskaPramanickSessolo2022,deBrito2025}, $Z'$ and $\BL$ extensions~\cite{ChikkaballiKowalska2023,Chikkaballi2023Zprime,Boos2022,KotlarskiKowalska2023,Carone2026}, dark matter~\cite{ReichertSmirnov2020,KowalskaSessolo2021}, and grand unification~\cite{EichhornHeldWetterich2020}.

The observed baryon-to-photon ratio $\eta_B=(6.12\pm0.04)\times10^{-10}$~\cite{Planck2020} requires the Sakharov conditions~\cite{Sakharov1967}. In the SM, $CP$ violation is too small, and the electroweak transition is a crossover~\cite{Kajantie1996,Donofrio2014}. In leptogenesis, the decays of heavy Majorana neutrinos produce a lepton asymmetry, which sphalerons partly convert into a baryon asymmetry~\cite{FukugitaYanagida1986,Davidson2008}. For hierarchical heavy neutrinos, this requires $M_1\gtrsim10^9\gev$~\cite{DavidsonIbarra2002}, while nearly degenerate ones give a resonant enhancement~\cite{Pilaftsis1997,PilaftsisUnderwood2004,PilaftsisUnderwood2005,Anisimov2006}. In the minimal gauged $\BL$ model~\cite{Davidson1979,MohapatraMarshak1980,MarshakMohapatra1980,Basso2009,Iso2011}, heavy neutrinos acquire mass through $\BL$ breaking and light neutrinos through the type-I seesaw mechanism. Heavy-neutrino decays can generate the asymmetry. Yet the $Z'$ keeps the heavy neutrinos close to equilibrium and suppresses the asymmetry~\cite{Pluemacher1997,FrereHambyeVertongen2009,RackerRoulet2009,Blanchet2010,Iso2011,Okada2012,HeeckTeresi2016,LiuXieYi2022}. Hence the same gauge coupling enters both the Higgs mass and the baryon asymmetry.

In this Letter, we ask whether any region of the parameter space of the minimal gauged $\BL$ model satisfies both the Higgs mass constraint from asymptotic safety and the requirements of thermal leptogenesis. We extend the analysis of Ref.~\cite{Kwapisz2019} by using three-loop running, imposing current dilepton limits, and including leptogenesis. We find that the measured Higgs mass requires $g_{\BL}(M_t)\approx0.36$, close to the largest value allowed by stability and perturbativity, and a top Yukawa coupling $3\sigma$ below its central value. For $g_{\BL}(M_t)=0.36$, the $Z'$ mass then lies below $9.4\tev$ for the Higgs mass within $2\sigma$ ($21\tev$ within $3\sigma$), and the heavy neutrinos and the singlet scalar lie at the 10~TeV scale. Hence thermal leptogenesis has to be resonant. In the unflavored approximation, we find a spectrum that yields a baryon asymmetry of the observed magnitude.

\prlhead{Model}The minimal $\BL$ model adds to the SM three right-handed neutrinos $N_i$ with $\BL$ charge $-1$, which cancel the gauge and gravitational anomalies, and a complex scalar $\phi$ with charge $+2$, whose vacuum expectation value breaks $U(1)_{\BL}$. The new gauge boson is the $Z'$, and $\widetilde g$ denotes the kinetic-mixing coupling between the hypercharge and $\BL$ gauge fields. The relevant terms of the Lagrangian and of the potential are given by
\begin{equation}
\begin{aligned}
{\cal L}&\supset Y_\nu\overline{L}\widetilde HN+\tfrac12y_M\phi\overline{N^c}N+\mathrm{H.c.},\\
V&\supset\lambda_1(H^\dagger H)^2+\lambda_2(\phi^\dagger\phi)^2+2\lambda_3(H^\dagger H)(\phi^\dagger\phi),
\end{aligned}
\label{eq:model}
\end{equation}
where $L$ and $H$ are the lepton and Higgs doublets and we take a degenerate Majorana Yukawa matrix, $Y_M=y_M\mathbf 1$. Neglecting the small scalar and gauge mixing and setting $\langle H\rangle=v/\sqrt2$ and $\langle\phi\rangle=v_{\BL}/\sqrt2$, we obtain
\begin{equation}
\begin{aligned}
M_{Z'}&=2g_{\BL}v_{\BL},\qquad M_N=y_Mv_{\BL}/\sqrt2,\\
M_\Phi&=\sqrt{2\lambda_2}\,v_{\BL},
\end{aligned}
\label{eq:masses}
\end{equation}
where the couplings are taken at $M_{Z'}$ and $\Phi$ is the mostly singlet scalar. The light-neutrino masses follow from the type-I seesaw, $m_\nu\simeq-m_DM_N^{-1}m_D^T$, with $m_D=vY_\nu/\sqrt2$.

We impose the initial condition $\lambda_3(M_t)=\widetilde g(M_t)=0$. A vanishing portal coupling is motivated by asymptotic safety~\cite{Eichhorn2019}. The same initial condition was used in Ref.~\cite{Kwapisz2019}. Both couplings are regenerated by the running: fermions with both charges generate $\widetilde g$ at one loop, and $\widetilde g$ and $g_{\BL}$ source the portal at one and two loops~\cite{Coriano2016}. Because both couplings run slowly, we approximate them by zero at the $Z'$ threshold.

For $g_{\BL}(M_t)\simeq0.36$, the ATLAS Run~2
dilepton data imply $M_{Z'}\gtrsim5.6\tev$ if the $Z'$ decays exclusively
into SM fermions~\cite{Queiroz2025}.
Both ATLAS and CMS have since combined their Run~2 and Run~3
dilepton data~\cite{ATLASDilepton2026,CMSDilepton2026}.
From the CMS exclusion contours (Fig.~6 of
Ref.~\cite{CMSDilepton2026}), we infer a lower bound of approximately
$6.3\tev$ on $M_{Z'}$. For the same coupling, the HL-LHC is projected to probe
$Z'$ masses up to approximately $7.3\tev$~\cite{Queiroz2025}.

\prlhead{Critical Higgs mass}For the ten couplings $(g_Y,g_2,g_3,\allowbreak g_{\BL},\widetilde g,\allowbreak y_t,\lambda_1,\allowbreak\lambda_2,\lambda_3,y_M)$, we use RGBeta~1.2.0~\cite{Thomsen2021RGBeta} to generate the matter contributions to the renormalization-group (RG) equations through three loops in the $\overline{\mathrm{MS}}$ scheme~\cite{PooleThomsen2019,BednyakovPikelner2021,DaviesHerrenThomsen2022,SteudtnerThomsen2024}. We cross-checked the one- and two-loop terms with PyR@TE~3~\cite{Sartore2021}. We take the SM part of the running and the next-to-next-to-leading-order (NNLO) matching from Ref.~\cite{Buttazzo2013}. Our numerical code was written with AI assistance (see the AI use disclosure). All new fields enter at $M_{Z'}$. Following Refs.~\cite{ShaposhnikovWetterich2010,Kwapisz2019,Kwapisz2021Thesis}, we take
\begin{equation}
\begin{aligned}
\beta_{x_j}&=\beta_{x_j}^{\rm matter}+a_jf(\mu)\,x_j,\\
f(\mu)&=\frac{\mu^2}{8\pi(\mpl^2+2\xi_0\mu^2)},
\end{aligned}
\label{eq:gravity}
\end{equation}
with $\mpl=2.4\times10^{18}\gev$, $\xi_0=0.02$ as in Ref.~\cite{Kwapisz2019} for the $\BL$ model, $a_g=-1$ for all gauge couplings including $\widetilde g$, $a_y=-1/2$ for the Yukawa couplings, and $a_\lambda=3$ for the quartics. Since the gauge coefficient depends on the scheme~\cite{RobinsonWilczek2006,Pietrykowski2007,FolkertsLitimPawlowski2012}, we treat the $a_j$ as phenomenological inputs. The running below $\mpl$ is insensitive to the precise values of $a_j$, which affect our results only through the coupling at the UV fixed point.

As in Ref.~\cite{Kwapisz2019}, we identify the predicted Higgs mass with the smallest value for which the potential stays bounded from below, $\lambda_1,\lambda_2\geq0$ and $\lambda_3+\sqrt{\lambda_1\lambda_2}\geq0$, and all couplings stay perturbative, $|g|,|y|<\sqrt{4\pi}$ and $|\lambda|<4\pi$, up to $\mpl$. We call it $\mcrit$ and find it by bisection in $\lambda_1(M_t)$. On the resulting trajectory, $\lambda_1$ reaches a minimum close to zero at $\mu\approx(3.6$--$5.6)\times10^{15}\gev$ and grows to $\lambda_1(\mpl)\approx0.002$. Hence the trajectory comes close to the Gaussian fixed point of $\lambda_1$, yet it does not reach it below $\mpl$.

We take $M_t=172.60\pm0.27\gev$~\cite{PDG2026} and, from the fit of Ref.~\cite{Buttazzo2013}, $y_t(M_t)=0.9330$, as well as the value lowered by $3\sigma_{y_t}$, $y_t(M_t)=0.9280$, with $\sigma_{y_t}\approx0.0017$. For the Higgs mass, we use $M_H=125.13\pm0.11\gev$~\cite{PDG2026}, which gives the $2\sigma_H$ band $[124.91,125.35]\gev$ and the $3\sigma_H$ band $[124.80,125.46]\gev$. We scan 40,000 points with $g_{\BL}(M_t)$ between 0.02 and 0.40, $M_{Z'}$ between 1 and $10^4\tev$, and $\lambda_2$ and $y_M$ at $M_{Z'}$ between 0 and 1, for both values of $y_t$.

\prlhead{The $\BL$ scale}Since the Higgs doublet carries no $\BL$ charge, $g_{\BL}$ lowers $\mcrit$ primarily through its effect on the running of $y_t$. The negative contribution of $g_{\BL}$ to $\beta_{y_t}$ accelerates the decrease of $y_t$ toward the UV, thereby weakening the destabilizing term $-6y_t^4$ in $16\pi^2\beta_{\lambda_1}$~\cite{Coriano2016,DiChiara2015,Das2017}. With $y_t$ lowered by $3\sigma_{y_t}$, increasing $g_{\BL}(M_t)$ from $0.02$ to $0.36$ reduces $\mcrit$ from $126.8\gev$ to $125.3\gev$, a shift of $1.5\gev$. For the central value of $y_t$, the minimum critical Higgs mass is $127.0\gev$, about $1.7\gev$ higher.

\begin{figure}[t]
\includegraphics[width=\letterfigurewidth]{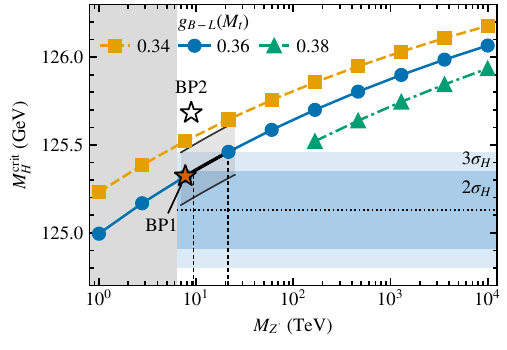}
\caption{Critical Higgs mass as a function of $M_{Z'}$ for a top Yukawa coupling $3\sigma$ below its central value and $\widetilde g(M_t)=\lambda_3(M_t)=0$. The symbols show the minimum values on the scan grid for $g_{\BL}(M_t)=0.34$, $0.36$, and $0.38$. The black line corresponds to $g_{\BL}(M_t)=0.36$ and $\lambda_2=y_M=0.1$. The surrounding band shows the matching uncertainty of $\pm0.15\gev$. The vertical dashed lines mark the upper bounds in Eq.~\eqref{eq:window}. The horizontal bands show the $2\sigma_H$ and $3\sigma_H$ intervals around the measured Higgs mass. The horizontal dotted line marks the central value. The gray region is excluded by the requirement $M_{Z'}>6.3\tev$. The stars mark the benchmarks in Table~\ref{tab:benchmarks}. Plotted with AI-assisted code (see the AI use disclosure).}
\label{fig:window}
\end{figure}

As we can see in Fig.~\ref{fig:window}, $g_{\BL}$ cannot be increased much beyond 0.36. Kinetic mixing is generated even for $\widetilde g(M_t)=0$ and accelerates the Abelian running. For larger $g_{\BL}$, the singlet quartic then turns negative or runs to strong coupling below $\mpl$. On our grid, points with $g_{\BL}(M_t)=0.38$ satisfy the constraints only for $M_{Z'}\gtrsim167\tev$. No points with $g_{\BL}(M_t)=0.40$ satisfy them. With $\lambda_1(M_t)$ held fixed, singlet stability on the slice $\lambda_2=y_M=0.1$ is lost already at $g_{\BL}(M_t)\approx0.374$. On the other hand, $g_{\BL}(M_t)=0.34$ gives $\mcrit\geq125.5\gev$ at $7.74\tev$, outside the $3\sigma_H$ band. After we impose the collider bound, the critical Higgs mass lies within $2\sigma_H$ of the measured value only for $g_{\BL}(M_t)\approx0.36$. For a heavier $Z'$, the new interaction acts over a shorter range of scales, so $\mcrit$ grows with $M_{Z'}$ by $0.17\gev$ between 7 and $25\tev$ for $\lambda_2=y_M=0.1$. For $g_{\BL}(M_t)=0.36$, this gives the window
\begin{equation}
6.3\tev<M_{Z'}\lesssim9.4\tev\ (21\tev)
\label{eq:window}
\end{equation}
for $M_H$ within $2\sigma_H$ ($3\sigma_H$), i.e., $v_{\BL}\lesssim12.5\tev$ ($28\tev$).

\begin{figure}[t]
\includegraphics[width=\letterfigurewidth]{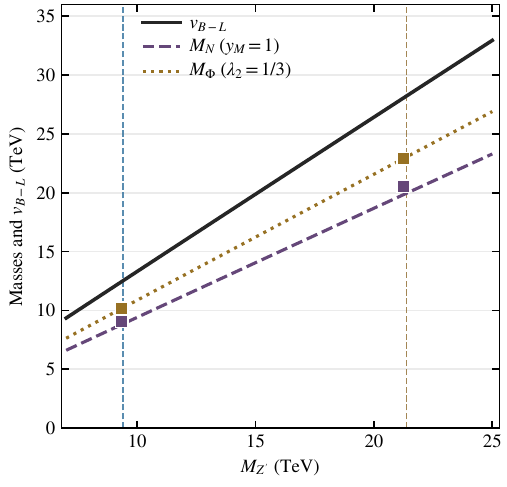}
\caption{Dependence of $v_{\BL}$, $M_N$, and $M_\Phi$ on $M_{Z'}$ at tree level for fixed couplings. The filled squares show the limits obtained by varying $y_M$ at $\lambda_2=1/3$ and requiring stability in both the Higgs and singlet sectors. These limits apply only to this slice of parameter space. The vertical lines mark the upper endpoints of the reference $2\sigma_H$ and $3\sigma_H$ windows for $M_{Z'}$. Plotted with AI-assisted code (see the AI use disclosure).}
\label{fig:mass-scaling}
\end{figure}

The terms $20\lambda_2^2$ and $96g_{\BL}^4$ in $16\pi^2\beta_{\lambda_2}$ drive $\lambda_2$ toward strong coupling, while $-3y_M^4$ drives it negative. As a result, $\lambda_2$ and $y_M$ are correlated, and at $M_{Z'}=7.74\tev$, no $\lambda_2\geq4/9$ is accepted. Of the sampled values of $\lambda_2$, $\lambda_2=1/3$ allows the largest $y_M$. On this slice, the Higgs bands, singlet stability, and Eq.~\eqref{eq:masses} give the following bounds for $g_{\BL}(M_t)=0.36$ (Fig.~\ref{fig:mass-scaling}). We find $M_N\lesssim9.1\tev$ with $M_\Phi\approx10.2\tev$ at $2\sigma_H$ and $M_N\lesssim20.6\tev$ with $M_\Phi\approx22.9\tev$ at $3\sigma_H$.

Agreement with the measured Higgs mass requires both the lowered top Yukawa coupling and a gauge coupling near its upper limit. These stringent requirements make the model predictive. For given $g_{\BL}$ and $M_{Z'}$, the critical trajectory fixes the Higgs quartic and hence the Higgs mass. The measured mass thus constrains the new gauge sector. Table~\ref{tab:benchmarks} lists BP1, a benchmark from Ref.~\cite{Przybyla2026Thesis}.

\begin{table}[t]
\caption{Benchmark spectra and critical Higgs masses for the central (C) and lowered (L) values of the top Yukawa coupling. The last column gives $|Y_B|/Y_B^{\rm obs}$ for $\kappa=1$, corresponding to mass splittings of half a decay width. Within the parameter range studied, the final baryon asymmetry is more sensitive to the particle masses and the kinematic opening or closing of reaction channels than to $g_{\BL}$.}
\label{tab:benchmarks}
\begin{ruledtabular}
\begin{tabular}{ccccccc}
 & $g_{\BL}(M_t)$ & $M_{Z'}$ & $M_N$ & $M_\Phi$ & $\mcrit$ (C/L) & $|Y_B|/Y_B^{\rm obs}$\\ & & \multicolumn{3}{c}{(TeV)} & (GeV) & \\
\hline
BP1 & 0.36  & 7.74 & 4.06 & 6.89  & 127.04/125.32 & 0.84\\
BP2 & 0.32 & 8.90 & 6.27 & 7.42  & 127.43/125.68 & 5.37
\end{tabular}
\end{ruledtabular}
\end{table}

\prlhead{Resonant leptogenesis}Since $M_N$ lies far below the hierarchical bound $M_1\gtrsim10^9\gev$, thermal leptogenesis from heavy-neutrino decays has to be resonant~\cite{Pilaftsis1997,PilaftsisUnderwood2004,PilaftsisUnderwood2005}. The Higgs mass sets only an upper bound on $M_N$. Leptogenesis from oscillations of lighter right-handed neutrinos~\cite{AkhmedovRubakovSmirnov1998,AsakaShaposhnikov2005,Klaric2021} is an alternative, which we do not consider.

The small splitting of the heavy neutrinos, with diagonal Majorana mass terms, can be generated radiatively~\cite{GonzalezFelipe2004,Okada2012} or at tree level~\cite{Lewandowski2018} (from differences of neutrino Yukawa couplings), and we treat it as a free parameter. We set $M_i-M_1=\kappa\Gamma_i/2$ for $i=2,3$, where the tree-level widths are given by $\Gamma_i=M_i(Y_\nu^\dagger Y_\nu)_{ii}/(8\pi)$. Following Ref.~\cite{CasasIbarra2001}, we construct $Y_\nu$ assuming normal ordering of the light-neutrino masses. For the complex orthogonal matrix $R$, we use the complex conjugate of the matrix given in Ref.~\cite{Lewandowski2018}.

Low-energy neutrino data leave $R$ undetermined, and the
baryon asymmetry can vary substantially with $R$.
In the unflavored approximation, we vary $\kappa$ at fixed $R$
to test whether a spectrum compatible with Higgs criticality
can generate a baryon asymmetry of the observed magnitude.
A systematic investigation of the constraints imposed by
leptogenesis on the minimal $\BL$ parameter space, including
flavor effects and variations of $R$, will be presented in a future publication. We conjecture that vacuum
stability and perturbativity generally impose stronger
constraints than leptogenesis does.

We solve the unflavored Boltzmann equations for the $N_i$ abundances and the total lepton asymmetry. We include decays, inverse decays, $\Delta L=1,2$ scatterings, and $Z'$-mediated annihilation $N_iN_i\leftrightarrow f\bar f$. We use the resonant $CP$ asymmetries $\varepsilon_i$ from Ref.~\cite{PilaftsisUnderwood2004}. We start from thermal $N_i$ abundances and zero asymmetry, and we convert the lepton asymmetry into $Y_B=n_B/s$ at $T_{\rm sph}=130\gev$~\cite{HarveyTurner1990,Donofrio2014}. The observed value is $Y_B^{\rm obs}\approx8.7\times10^{-11}$~\cite{Planck2020}.

The two requirements pull in opposite directions. The Higgs mass requires a value of $g_{\BL}$ near its upper limit, yet a larger $g_{\BL}$ keeps the heavy neutrinos in equilibrium longer~\cite{Blanchet2010,Iso2011,HeeckTeresi2016}.

The mass hierarchy is particularly important for resonant leptogenesis. When $M_{Z'}>2M_N$ or $M_\Phi>2M_N$, the corresponding decays and inverse decays can keep the heavy neutrinos close to thermal equilibrium and suppress the final baryon asymmetry. Consequently, successful leptogenesis may favor $2M_N>\max(M_{Z'},M_\Phi)$. Interestingly, the upper bound on $M_N$ depends only weakly on the critical value of $\lambda_2$, whereas the scalar mass grows as $\sqrt{\lambda_2}$. For example, at $M_{Z'}=7.74\tev$, increasing $\lambda_2$ from $0.05$ to $1/3$ raises $M_N^{\max}$ from $6.91$ to $7.51\tev$, while $M_\Phi$ increases from $3.27$ to $8.44\tev$. As shown in Fig.~\ref{fig:mass-scaling}, for $\lambda_2=1/3$, the requirements yield the indicative upper bounds on $M_N$ and $M_{\Phi}$.

For BP1, $|Y_B|/Y_B^{\rm obs}=0.84$ at $\kappa=1$, and the yield changes by a factor of four between $\kappa=0.5$ and $2$. Varying the resonant splittings through $\kappa$ can thus substantially change the baryon asymmetry while leaving the overall mass spectrum essentially unchanged. The yield is also sensitive to the spectrum itself. The decays $Z'\to NN$ and $\Phi\to NN$ are kinematically forbidden for both benchmarks. In particular, BP1 lies close to the $Z'\to NN$ threshold, $2M_N/M_{Z'}=1.05$, where the yield varies rapidly with this ratio, as we have checked. Furthermore, at BP1, the $N_2$ and $N_3$ contributions have opposite signs, and the sum of the magnitudes of all three contributions exceeds the net asymmetry by a factor of about 15. This cancellation makes $Y_B$ particularly sensitive to the Yukawa texture and reaction rates. Nevertheless, within our approximations, Higgs criticality and successful leptogenesis can be realized simultaneously. For~BP1, the critical Higgs mass lies within $2\sigma_H$ of the measured value, and the predicted baryon asymmetry is of the observed magnitude.

\prlhead{Discussion}First, one can argue that $\mcrit$ is just the lower bound from vacuum stability. Indeed, at fixed couplings, it is the same for all sampled $a_\lambda$ between $-1$ and 3 and $|a_{g_{\BL}}|$ between 0.01 and 100, since in these runs $\lambda_1$ reaches its minimum at $(2.5$--$5.6)\times10^{15}\gev$, where the gravitational correction is Planck suppressed. Yet only for $a_\lambda>0$ is $\lambda_1$ a prediction. The trajectory must remain critical even above $\mpl$. A common positive $a_\lambda$ would also predict $\lambda_2$ and $\lambda_3$, as in the conformal SM~\cite{Grabowski2019}. Here, we treat both as inputs at $M_{Z'}$.

Second, for a UV-complete Abelian sector, $g_{\BL}$ has to stay below the UV-repulsive interacting fixed point of the gauge couplings. At one loop, for a common coefficient $a_g$ of all gauge couplings and $\widetilde g=0$ at $M_{Z'}=10\tev$, $g_{\BL}(M_t)=0.36$ satisfies this only for $a_g\lesssim-0.208$, i.e., for a gravitational strength $f_g=-a_g/(16\pi\xi_0)\gtrsim0.21$. This exceeds the strengths $f_g\approx0.01$--$0.06$ used in or derived from Refs.~\cite{ChikkaballiKowalska2023,EichhornHeld2018Top}. In particular, the weaker gravitational corrections explored in
Ref.~\cite{Carone2026} in connection with the top--bottom mass hierarchy
would imply $g_{\BL}(M_t)\lesssim0.16$--$0.29$ in our setup.

Third, the theoretical uncertainty in $\mcrit$ is comparable
to the experimental uncertainty $\sigma_H$. The NNLO matching
of the SM Higgs quartic coupling at $M_t$ introduces an
uncertainty of approximately $0.15\gev$ in
$\mcrit$~\cite{Buttazzo2013}. Moreover, at $M_{Z'}=10\tev$, the three-loop running
lowers $\mcrit$ by approximately $0.22\gev$ relative to
the two-loop result. We have also neglected the four-loop
QCD corrections to the top-quark mass
matching~\cite{Marquard2015} and the uncertainty associated
with the interpretation of the measured top-quark
mass~\cite{Hoang2020}. Since $\mcrit$ increases by only
$0.17\gev$ as $M_{Z'}$ increases from 7 to $25\tev$,
an upward shift of $0.15\gev$ would close the $2\sigma_H$
window above $7\tev$, while a downward shift of the same
magnitude would extend its upper edge beyond $25\tev$.
Consequently, the upper bounds in Eq.~\eqref{eq:window}
are particularly sensitive to theoretical uncertainties.

The results also depend on the boundary conditions at the
$\BL$ threshold. For $g_{\BL}(M_t)=0.36$, $M_{Z'}=10\tev$,
$\lambda_2=y_M=0.1$, and the lowered top Yukawa coupling,
increasing $\widetilde g(M_t)$ from zero to $0.008$
lowers $\mcrit$ by $0.11\gev$. A positive Higgs-portal
coupling can further lower the critical Higgs mass through
the scalar threshold correction~\cite{EliasMiro2012b,Lebedev2012}.
Near the upper limit of the allowed values of
$\lambda_2$, the three-loop contribution to
$\beta_{\lambda_2}$ can exceed the one-loop contribution
in magnitude, suggesting a breakdown of the perturbative
expansion. The resulting upper bounds on $M_N$, $M_\Phi$,
and $g_{\BL}$ are therefore only indicative. The mass bounds
still point to the TeV scale.

Finally, our unflavored Boltzmann equations employ a single
neutrino Yukawa texture and apply the two-state regulator of
Ref.~\cite{PilaftsisUnderwood2004} to each pair of nearly
degenerate heavy neutrinos whose mass splittings are comparable
to their decay widths. 
We also neglect reactions involving the singlet scalar
$\Phi$~\cite{DevMohapatraZhang2018}. In a separate calculation,
we found that including these reactions reduced the absolute value
of the final baryon asymmetry by an order of magnitude
when the decay $\Phi\to NN$ was kinematically allowed. Both BP1 and BP2
satisfy $M_\Phi<2M_N$ and $M_{Z'}<2M_N$, suppressing
additional mechanisms that maintain the heavy neutrinos
in thermal equilibrium. These observations suggest that
successful leptogenesis may favor particular mass hierarchies
within the $\BL$ sector.

At TeV temperatures, charged-lepton flavors are
resolved~\cite{Abada2006,Nardi2006}, while a consistent
treatment of coherent oscillations among the nearly degenerate
heavy neutrinos requires a density-matrix
formalism~\cite{Dev2014,Dev2015,Klaric2021}.
A quantitative investigation of these effects is left
for future work.

\prlhead{Conclusions}We have examined whether a single particle spectrum in the minimal gauged $\BL$ model can account for both Planck-scale Higgs criticality and thermal leptogenesis. Three lessons can be learned from our investigation. First, the $\BL$ gauge coupling lowers $\mcrit$ by $1.5\gev$, which brings it within $2\sigma_H$ of the measured value only for $g_{\BL}(M_t)\approx0.36$, close to its upper limit, and only if the top Yukawa coupling is lowered by $3\sigma$. Second, for $g_{\BL}(M_t)=0.36$, the $Z'$ then lies below about $9.4\tev$ at $2\sigma_H$ ($21\tev$ at $3\sigma_H$), which can be tested at future hadron colliders~\cite{FCChh2019}, and the heavy neutrinos and the singlet scalar lie at the 10~TeV scale. Third, thermal leptogenesis has to be resonant, and in the unflavored approximation, BP1 gives $|Y_B|$ of the observed magnitude. These conclusions rely on a top Yukawa coupling $3\sigma$ below its central value and on the assumption that both the Higgs portal coupling and kinetic mixing vanish at the $Z'$ threshold. A more precise measurement of the top-quark mass could therefore rule out this scenario or strengthen the case for it.

\begin{acknowledgments}
\prlhead{Acknowledgments}We thank K.~A.~Meissner and A.~Lewandowski for valuable discussions.
B.Z. was supported by the National Science Centre, Poland, grant No. 2023/49/N/ST2/03314. This research was carried out with the support of the Interdisciplinary Centre for Mathematical and Computational Modelling, University of Warsaw (ICM UW), under computational allocation No. GS82-12.
\end{acknowledgments}

\prlhead{Conflicts of interest}The authors declare no conflict of interest.

\prlhead{AI use disclosure}We used OpenAI's GPT-5.6 Sol in July and August 2026 and GPT-6 Astra in September 2026, both exclusively through Codex. These models helped us write and debug the code that integrates the RG and Boltzmann equations and runs the parameter scans, write the plotting scripts, organize the literature, and draft parts of an earlier version of the text. We validated the RG code by reproducing the results of Ref.~\cite{Kwapisz2019} and comparing our two-loop $\BL$ beta functions with those of Ref.~\cite{Coriano2016}. We also reproduced benchmark results for the Boltzmann equations. We tested numerical convergence by varying the solver tolerances and compared results from independent implementations. In December 2026, we used Claude Opus 5.5 (Anthropic) to review the earlier draft, to check its numbers and references against our data files and the cited sources, to propose additional references, to plot Fig.~\ref{fig:window} from our data, and to restructure, shorten, and rewrite this Letter. We also used GPT-6.3 Astra (OpenAI) through Codex to plot Fig.~\ref{fig:mass-scaling} and for language editing. We directed the use of all four models and take full responsibility for the content of this Letter.

\bibliography{references}

\end{document}